\documentclass[pre,onecolumn,11pt,a4paper,superscriptaddress,nofootinbib]{revtex4-1}

\usepackage[margin=2.5cm]{geometry}
\usepackage{amsmath,amssymb,amsfonts}
\usepackage{graphicx}
\usepackage{booktabs}

\newcommand{\D}{\mathrm{d}}
\renewcommand{\vec}{\mathbf}
\newcommand{\MW}{\mathcal{M}}
\newcommand{\E}{\mathbb{E}}
\newcommand{\Prob}{\mathbb{P}}
\newcommand{\eref}[1]{(\ref{#1})}

\begin{document}

\title{Universality classes for the displacement statistics of a coupled passive particle from occupation-time limit theorems}

\author{Adrian Baule}
\email{a.baule@qmul.ac.uk}
\affiliation{School of Mathematical Sciences, Queen Mary University of London, London E1 4NS, UK}
\date{\today}

\begin{abstract}
We consider a passive particle that is driven by a short-range, non-reciprocal interaction with a randomly moving driver particle. Using a limit theorem for occupation times due to Kasahara, we derive the exact long-time displacement distribution, including the non-universal scale factor in closed form. For a Brownian driver in $d=1$ and $d=2$ we recover the universal scaling function found recently by Basu, Krapivsky and Majumdar, and provide the exact result for the missing scale factor, which depends on the interaction potential $V$ only through $\int V^2\,\D x$. We then consider a driver performing a one-dimensional L\'evy flight of index $1<\mu<2$, which generates a continuous family of universality classes that interpolates between the one-dimensional Brownian case ($\mu=2$) and the marginal, logarithmic case ($\mu=1$), which coincides with the two-dimensional Brownian case. All predictions, including the scale factors, are confirmed by numerical simulations without any fitting parameters.
\end{abstract}

\maketitle

\section{Introduction}

Consider two overdamped particles in $d$ dimensions: a \emph{driver} with position $\vec Y(t)$ that moves randomly, and a \emph{passive} particle with position $\vec X(t)$ that has no noise of its own and is moved only by a non-reciprocal force exerted by the driver,
\begin{equation}
\label{model}
\dot{\vec X}(t)=\vec f\big(\vec Y(t)-\vec X(t)\big),\qquad \vec f=-\nabla V .
\end{equation}
This model was introduced and analysed by Basu, Krapivsky and Majumdar~\cite{Basu:2024aa} for a Brownian driver, motivated among other things by the motion of a tagged particle displaced by a single vacancy in an exclusion process~\cite{Toroczkai:1997,Newman:1999}. Related passive particles driven by fluctuating environments have also been studied in the mathematical literature~\cite{Huveneers:2023}. The key observation of~\cite{Basu:2024aa} is that, for short-range potentials, the long-time statistics of $\vec X(t)$ are \emph{universal}. They depend on the details of $V$ only through a single scale factor. In $d=1$ the typical displacement grows as $t^{1/4}$, with a non-Gaussian scaling function. In $d=2$ it grows as $\sqrt{\log t}$, with a scaling function given by a modified Bessel function. For $d\ge3$ the displacement remains finite.

The analysis in~\cite{Basu:2024aa} starts from the observation that, since $|\vec X(t)|\ll|\vec Y(t)|$ at long times, the passive particle's displacement is well approximated by an additive functional of the driver alone,
\begin{equation}
\label{functional}
\vec X(t)\simeq\int_0^t\D u\,\vec f(\vec Y(u)),\qquad \vec Y(0)=\vec X(0)=\vec 0 .
\end{equation}
The statistics of~\eref{functional} were then obtained in~\cite{Basu:2024aa} from an approximate treatment of the moments, involving an ultraviolet cutoff, and from a renewal argument based on returns of the driver to the interaction region. The scaling functions obtained in this way are exact, but the scale factors were determined in closed form only for special potentials (square well and tent potential in $d=1$). In other cases they were fitted to simulations.

The large-time behaviour of additive functionals $\int_0^t g(\vec Y(u))\,\D u$ of recurrent Markov processes is a classical topic in probability theory. For $g\ge0$, it is described by the theorems of Kallianpur and Robbins~\cite{Kallianpur:1953} and Darling and Kac~\cite{Darling:1957}. The rescaled occupation time then converges to a one-sided Mittag-Leffler distribution~\cite{Bingham:1971}. In physics, such results underlie the statistics of residence times in weakly non-ergodic and infinite-ergodic systems~\cite{Aaronson:1997,Barkai:2006}. Here the relevant case is the complementary one, $\int g=0$, where positive and negative contributions cancel to leading order. For one-dimensional Brownian motion this case was treated by Papanicolaou, Stroock and Varadhan~\cite{Papanicolaou:1977}. A general limit theorem for Markov processes whose resolvent has a suitable small-$s$ expansion was proven by Kasahara~\cite{Kasahara:1977aa}, with a functional version given in~\cite{Kasahara:1979}.

The purpose of this paper is to show that Kasahara's theorem gives a short, exact and general derivation of the universal statistics of~\eref{functional}. In particular:
\begin{itemize}
\item[(i)] The scale factor is obtained in closed form for arbitrary short-range potentials. In terms of the Fourier transform $\hat V$ of the potential and the characteristic exponent $\Psi(\vec k)$ of the driver it reads $\vec e^{\mathsf T}\mathsf C\,\vec e$, with $\mathsf C_{ij}=\int\frac{\D^d k}{(2\pi)^d}\,k_ik_j|\hat V(\vec k)|^2/\Psi(\vec k)$. For a Brownian driver in $d=1$ this reduces to $\int V^2\D x/D$. It reproduces the exact results of~\cite{Basu:2024aa} for the square-well and tent potentials and predicts the factors that were previously fitted.
\item[(ii)] The precise condition for universality in $d=1$ is $V(+\infty)=V(-\infty)$. Symmetry of the potential is not needed.
\item[(iii)] In $d=2$ every one-dimensional projection of $\vec X(t)$ is asymptotically Laplace distributed. This yields the full isotropic $K_0$ distribution of~\cite{Basu:2024aa} with an explicit scale factor, and an anisotropic generalisation.
\item[(iv)] For a driver performing a one-dimensional L\'evy flight of index $1<\mu<2$ we find new universality classes. The displacement grows as $t^{(\mu-1)/(2\mu)}$ and has a bilateral M-Wright distribution of order $(\mu-1)/(2\mu)$.
\end{itemize}
All of these predictions are verified by direct numerical simulation.

The paper is organised as follows. Section~\ref{sec:theorem} states Kasahara's theorem, sketches its proof via moments, and collects properties of the limiting distributions. Section~\ref{sec:C} derives a general formula for the scale factor. Sections~\ref{sec:BM1}--\ref{sec:levy} apply these results to Brownian drivers in $d=1$ and $d=2$ and to L\'evy flights. Section~\ref{sec:numerics} compares with simulations, and section~\ref{sec:conclusion} concludes.

\section{Kasahara's limit theorem}
\label{sec:theorem}

\subsection{Statement}

Let $\vec Y(t)$ be a Markov process in $\mathbb{R}^d$ with transition density $G(\vec x,t|\vec y,0)$ and resolvent (Laplace transform)
\begin{equation}
\hat G(\vec x,s|\vec y)=\int_0^\infty\D t\,e^{-st}\,G(\vec x,t|\vec y,0).
\end{equation}
Following Kasahara~\cite{Kasahara:1977aa}, we assume that for $s\to0$ the resolvent decomposes as
\begin{equation}
\label{propagator}
\hat G(\vec x,s|\vec y)=h(s)+u(\vec x,\vec y)+\epsilon(\vec x,\vec y;s),
\end{equation}
where $h(s)\to\infty$ is independent of the positions, $u$ is finite, and $\epsilon\to0$ as $s\to0$, locally uniformly in $\vec x,\vec y$. We further assume that $h$ is regularly varying,
\begin{equation}
\label{hreg}
h(s)=s^{-\alpha}L(1/s),\qquad 0\le\alpha\le1,
\end{equation}
with $L$ slowly varying. Equation~\eref{propagator} with $h(s)\to\infty$ expresses the recurrence of $\vec Y$. The exponent $\alpha$ characterises how slowly the process returns to a bounded region.

Let $g:\mathbb{R}^d\to\mathbb{R}$ be bounded and sufficiently rapidly decaying (Kasahara assumes compact support; the extension to functions decaying faster than any power is standard) with
\begin{equation}
\label{gcond}
\int\D^d x\,g(\vec x)=0,
\end{equation}
and define
\begin{equation}
\label{Cdef}
C=\int\D^d x\int\D^d y\;g(\vec x)\,u(\vec x,\vec y)\,g(\vec y).
\end{equation}
Then~\cite{Kasahara:1977aa}
\begin{equation}
\label{limit2}
\lim_{t\to\infty}\Prob\left\{\frac{1}{\sqrt{C\,h(1/t)}}\int_0^t\D u\,g(\vec Y(u))<z\right\}=\int_{-\infty}^z\D\zeta\,M_{\alpha/2}(\zeta),
\end{equation}
where $M_\nu$ denotes the \emph{bilateral Mittag-Leffler distribution} of order $\nu$, which is uniquely determined by its moments
\begin{equation}
\label{mlmoments}
\int_{-\infty}^{\infty}\D z\,z^n M_\nu(z)=\frac{1+(-1)^n}{2}\,\frac{n!}{\Gamma(\nu n+1)}.
\end{equation}

\subsection{Sketch of proof}

Because it is short and explains the structure of the result, we outline the moment calculation that underlies~\eref{limit2} ignoring some technical details. Write $Z(t)=\int_0^t g(\vec Y(u))\,\D u$. Time-ordering the integrals in the $n$-th moment of $Z(t)$ and using the Markov property gives
\begin{equation}
\E[Z(t)^n]=n!\int_{0<t_1<\dots<t_n<t}\prod_{i=1}^n\D t_i\int\prod_{i=1}^n\D^d x_i\,g(\vec x_i)\,G(\vec x_1,t_1|\vec 0)\prod_{i=2}^nG(\vec x_i,t_i-t_{i-1}|\vec x_{i-1}).
\end{equation}
The Laplace transform with respect to $t$ factorises,
\begin{equation}
\label{momLT}
\int_0^\infty\D t\,e^{-st}\E[Z(t)^n]=\frac{n!}{s}\int\prod_{i=1}^n\D^d x_i\,g(\vec x_i)\;\hat G(\vec x_1,s|\vec 0)\prod_{i=2}^n\hat G(\vec x_i,s|\vec x_{i-1}).
\end{equation}
We now insert~\eref{propagator} for each of the $n$ resolvents. A factor $h(s)$ carries no position dependence. By~\eref{gcond}, any term in which some $\vec x_i$ appears in no factor $u$ vanishes. Each $u(\vec x_i,\vec x_{i-1})$ connects two consecutive variables, so the most divergent surviving terms are obtained by pairing $(\vec x_1,\vec x_2),(\vec x_3,\vec x_4),\dots$ with factors $u$ and taking $h$ for the remaining resolvents. For $n=2m$ this gives $m$ factors $h(s)$ and $m$ factors $C$. For odd $n$ at most $(n-1)/2$ factors $h$ survive, so the odd moments are subleading. Hence
\begin{equation}
\int_0^\infty\D t\,e^{-st}\E[Z(t)^{2m}]\simeq\frac{(2m)!}{s}\,C^m h(s)^m=(2m)!\,C^m\,s^{-1-m\alpha}L(1/s)^m ,
\end{equation}
and Karamata's Tauberian theorem~\cite{Bingham:1987} yields
\begin{equation}
\label{moments}
\E[Z(t)^{2m}]\simeq\frac{(2m)!}{\Gamma(m\alpha+1)}\big[C\,h(1/t)\big]^m,\qquad t\to\infty .
\end{equation}
These are the moments~\eref{mlmoments} of $M_{\alpha/2}$, rescaled by $\sqrt{C h(1/t)}$. Since $M_{\alpha/2}$ is determined by its moments, the method of moments gives~\eref{limit2}. Note that~\eref{moments} with $m=1$ also gives the exact asymptotic variance,
\begin{equation}
\label{variance}
\E[Z(t)^2]\simeq\frac{2\,C\,h(1/t)}{\Gamma(1+\alpha)}.
\end{equation}

\subsection{Properties of the limiting distribution}

The bilateral Mittag-Leffler distribution has several useful representations.

\emph{Characteristic function.} Summing the moment series gives
\begin{equation}
\label{charfun}
\int_{-\infty}^{\infty}\D z\,e^{ikz}M_{\nu}(z)=\sum_{m=0}^\infty\frac{(-k^2)^m}{\Gamma(2\nu m+1)}=E_{2\nu}(-k^2),
\end{equation}
where $E_a(x)=\sum_m x^m/\Gamma(am+1)$ is the Mittag-Leffler function~\cite{Haubold:2011}. Thus $E_{1/2}(-k^2)=e^{k^4}\mathrm{erfc}(k^2)$ for $\nu=1/4$, $E_0(-k^2)=1/(1+k^2)$ for $\nu=0$ and $E_1(-k^2)=e^{-k^2}$ for $\nu=1/2$.

\emph{Explicit density.} $M_\nu$ is expressed through the M-Wright (Mainardi) function~\cite{Mainardi:2010}
\begin{equation}
\label{MWright}
\MW_\nu(x)=\sum_{n=0}^\infty\frac{(-x)^n}{n!\,\Gamma(1-\nu-\nu n)},\qquad 0\le\nu<1,
\end{equation}
whose moments on the half-line are $\int_0^\infty x^n\MW_\nu(x)\D x=n!/\Gamma(\nu n+1)$. Comparing with~\eref{mlmoments},
\begin{equation}
\label{Mbil}
M_\nu(z)=\tfrac12\,\MW_\nu(|z|).
\end{equation}
Special cases are $\MW_0(x)=e^{-x}$, so that $M_0(z)=\frac12e^{-|z|}$ is the Laplace distribution, and $\MW_{1/2}(x)=e^{-x^2/4}/\sqrt\pi$, so that $M_{1/2}$ is Gaussian.

\emph{Gaussian mixture.} The Darling--Kac limit law of occupation times, i.e., the case $g\ge 0$, is the one-sided Mittag-Leffler distribution of index $\alpha$, which has density $\MW_\alpha(\tau)$. One can check from the moments that
\begin{equation}
\label{subordination}
M_{\alpha/2}(z)=\int_0^\infty\D\tau\;\MW_\alpha(\tau)\,\frac{1}{\sqrt{4\pi\tau}}\,e^{-z^2/(4\tau)} .
\end{equation}
This makes the physics transparent. Each visit of the driver to the interaction region gives the passive particle a random kick with zero mean. Conditioned on the (rescaled) time $\tau$ spent near the origin, the displacement is therefore Gaussian with variance proportional to $\tau$. The universal law results from averaging this Gaussian over the Mittag-Leffler distribution of $\tau$. This is the continuum version of the renewal argument of~\cite{Basu:2024aa}. For one-dimensional Brownian motion it corresponds to the subordination representation $Z(t)\approx\sqrt{2C}\,W(\ell_t)$, with $W$ an independent Brownian motion and $\ell_t$ a local time distributed according to $\MW_\alpha$~\cite{Papanicolaou:1977}.

\emph{Asymptotics.} For small arguments,
\begin{equation}
M_\nu(z)=\frac{1}{2\Gamma(1-\nu)}-\frac{|z|}{2\Gamma(1-2\nu)}+O(z^2),
\end{equation}
so the density has a cusp at the origin for all $0\le\nu<1/2$. For large arguments a saddle-point analysis gives~\cite{Mainardi:2010}
\begin{equation}
\label{tails}
M_\nu(z)\simeq\frac{1}{2\sqrt{2\pi(1-\nu)}}\,(\nu|z|)^{\frac{\nu-1/2}{1-\nu}}\exp\!\left[-\frac{1-\nu}{\nu}\,(\nu|z|)^{\frac{1}{1-\nu}}\right],\qquad |z|\to\infty,
\end{equation}
a stretched exponential with exponent $1/(1-\nu)\in[1,2]$.

\section{The scale factor for translation-invariant drivers}
\label{sec:C}

For the applications below, $\vec Y$ is a L\'evy process, i.e.\ a process with stationary independent increments, so that
\begin{equation}
\E\big[e^{i\vec k\cdot\vec Y(t)}\big]=e^{-t\Psi(\vec k)},\qquad \hat G(\vec x,s|\vec y)=\int\frac{\D^d k}{(2\pi)^d}\,\frac{e^{i\vec k\cdot(\vec x-\vec y)}}{s+\Psi(\vec k)},
\end{equation}
with characteristic exponent $\Psi(\vec k)=D|\vec k|^2$ for Brownian motion with $\langle\eta_i(t)\eta_j(t')\rangle=2D\delta_{ij}\delta(t-t')$, and $\Psi(k)=K|k|^\mu$ for a symmetric L\'evy flight in $d=1$.

The constant $C$ in~\eref{Cdef} does not depend on how the finite part of $\hat G$ is split between $h$ and $u$, because of~\eref{gcond}. It can be written as
\begin{equation}
C=\lim_{s\to0}\int\D^dx\int\D^dy\;g(\vec x)\hat G(\vec x,s|\vec y)g(\vec y)=\lim_{s\to0}\int\frac{\D^dk}{(2\pi)^d}\frac{|\hat g(\vec k)|^2}{s+\Psi(\vec k)} ,
\end{equation}
where $\hat g(\vec k)=\int\D^dx\,e^{-i\vec k\cdot\vec x}g(\vec x)$. Since $\hat g(\vec 0)=0$ by~\eref{gcond}, the limit is finite whenever $\hat g(\vec k)=O(|\vec k|)$ and $|\vec k|^2/\Psi(\vec k)$ is integrable near the origin. This is the case for all examples below. We now take $g=\vec e\cdot\vec f$ to be the projection of the force on a unit vector $\vec e$, with $\vec f=-\nabla V$, so that $\hat g(\vec k)=-i(\vec e\cdot\vec k)\hat V(\vec k)$. This gives the central formula
\begin{equation}
\label{Cgeneral}
C_{\vec e}=\vec e^{\mathsf T}\mathsf C\,\vec e,\qquad \mathsf C_{ij}=\int\frac{\D^dk}{(2\pi)^d}\,\frac{k_ik_j\,|\hat V(\vec k)|^2}{\Psi(\vec k)} .
\end{equation}
It is manifestly positive and, by Parseval's theorem, reduces to simple real-space integrals in the Brownian case. Note that the sign of $V$ is irrelevant. Attractive and repulsive potentials of the same shape lead to identical long-time statistics.

\emph{Condition for universality in $d=1$.} Equation~\eref{gcond} for $g=f=-V'$ reads $V(-\infty)=V(+\infty)$. This is the only condition on the shape of the potential. In particular, asymmetric potentials such as $V(x)=(1+2x)e^{-x^2}$ belong to the same universality class as symmetric ones (see section~\ref{sec:numerics}). If instead $V(-\infty)\ne V(+\infty)$, the force has a non-zero integral and the Darling--Kac theorem applies. $X(t)$ then grows like $h(1/t)$ times a one-sided Mittag-Leffler variable, and the universal behaviour discussed here is lost.

\section{Brownian driver in one dimension}
\label{sec:BM1}

For one-dimensional Brownian motion,
\begin{equation}
\hat G(x,s|y)=\frac{1}{2\sqrt{Ds}}\,e^{-|x-y|\sqrt{s/D}}=\frac{1}{2\sqrt{Ds}}-\frac{|x-y|}{2D}+O(\sqrt s),
\end{equation}
so that $h(s)=(4Ds)^{-1/2}$, $\alpha=1/2$ and $u(x,y)=-|x-y|/(2D)$. From~\eref{Cgeneral} and Parseval's theorem,
\begin{equation}
\label{C1}
C=\frac{1}{D}\int_{-\infty}^\infty\D x\,V(x)^2 .
\end{equation}
The same result follows from~\eref{Cdef} by integrating by parts twice and using $\partial_x\partial_y|x-y|=-2\delta(x-y)$. With $h(1/t)=\sqrt t/(2\sqrt D)$, Kasahara's theorem gives
\begin{equation}
\label{result1}
p(x,t)\simeq\frac{1}{c_1t^{1/4}}\,M_{1/4}\!\left(\frac{x}{c_1t^{1/4}}\right),\qquad c_1^2=\frac{1}{2D^{3/2}}\int_{-\infty}^{\infty}\D\xi\,V(\xi)^2 .
\end{equation}
The scaling function $M_{1/4}(z)=\frac12\MW_{1/4}(|z|)$ coincides with the function
\begin{equation}
\mathcal F_1(z)=\frac{1}{\pi\sqrt2}\int_0^\infty\frac{\D u}{\sqrt u}\exp\left[-\frac{z^2}{8u}-u^2\right]
\end{equation}
obtained in~\cite{Basu:2024aa}. Indeed, a direct Gaussian integration gives
\begin{equation}
\int_{-\infty}^{\infty}\D z\,z^{2m}\mathcal F_1(z)=\frac{4^m(2m-1)!!\,\Gamma\big(\frac{m+1}{2}\big)}{\sqrt\pi}=\frac{(2m)!}{\Gamma(m/2+1)},
\end{equation}
in agreement with~\eref{mlmoments}. The representation of $\mathcal F_1$ as a Gaussian mixture in~\cite{Basu:2024aa} is precisely~\eref{subordination} with $\alpha=1/2$, for which $\MW_{1/2}$ is a half-Gaussian. The tail~\eref{tails} with $\nu=1/4$ reproduces the asymptotics $\mathcal F_1(z)\simeq 2^{1/6}(3\pi)^{-1/2}z^{-1/3}\exp[-3(z/4)^{4/3}]$ of~\cite{Basu:2024aa}. From~\eref{variance} the mean-squared displacement is
\begin{equation}
\label{msd1}
\langle X^2(t)\rangle\simeq\frac{2}{\sqrt\pi}\,\frac{\sqrt t}{D^{3/2}}\int_{-\infty}^{\infty}\D x\,V(x)^2 .
\end{equation}

\emph{Comparison with known cases.} For the square well $V=V_0\,\Theta(R-|x|)$ we have $\int V^2=2RV_0^2$, so~\eref{result1} gives $c_1=V_0\sqrt R/D^{3/4}$ and~\eref{msd1} gives $\langle X^2\rangle\simeq4RV_0^2\sqrt t/\sqrt{\pi D^3}$. For the tent potential $V=V_0(1-|x|/R)\Theta(R-|x|)$ we have $\int V^2=2RV_0^2/3$ and $c_1^2=RV_0^2/(3D^{3/2})$. Both results agree with those obtained in~\cite{Basu:2024aa}. For the Gaussian potential $V=V_0e^{-x^2/R^2}$, for which the scale factor was obtained numerically in~\cite{Basu:2024aa}, we predict
\begin{equation}
c_1^2=\sqrt{\frac{\pi}{2}}\,\frac{RV_0^2}{2D^{3/2}} .
\end{equation}
More generally, \eref{result1} shows that potentials with the same value of $\int V^2\D x$ are indistinguishable at long times.

\section{Brownian driver in two dimensions}
\label{sec:BM2}

In $d=2$ we consider isotropic potentials $V(r)$. Since Kasahara's theorem concerns scalar functionals, we first consider the projection $X_{\vec e}(t)=\vec e\cdot\vec X(t)$ on an arbitrary unit vector $\vec e$, which is of the form~\eref{functional} with $g=\vec e\cdot\vec f$. This function satisfies~\eref{gcond} because $\int\D^2x\,\vec f=-\int\D^2x\,\nabla V=0$. The two-dimensional resolvent is
\begin{equation}
\hat G(\vec x,s|\vec y)=\frac{1}{2\pi D}K_0\!\left(|\vec x-\vec y|\sqrt{s/D}\right)=\frac{1}{4\pi D}\log\frac1s-\frac{1}{2\pi D}\log|\vec x-\vec y|+\mathrm{const}+o(1),
\end{equation}
so that $h(s)=\log(1/s)/(4\pi D)$ and $\alpha=0$. Equation~\eref{Cgeneral} with $\Psi=D|\vec k|^2$ and the angular average $\langle(\vec e\cdot\vec k)^2\rangle=|\vec k|^2/2$ gives $C_{\vec e}=\frac{1}{2D}\int\D^2x\,V^2$, independent of $\vec e$. Kasahara's theorem then states that every projection is asymptotically Laplace distributed,
\begin{equation}
\label{result2}
p(x_{\vec e},t)\simeq\frac{1}{\sqrt{c_2\log t}}\,M_0\!\left(\frac{x_{\vec e}}{\sqrt{c_2\log t}}\right)=\frac{1}{2\sqrt{c_2\log t}}\,e^{-|x_{\vec e}|/\sqrt{c_2\log t}},\qquad c_2=\frac{1}{8\pi D^2}\int\D^2x\,V^2 .
\end{equation}

\emph{Full two-dimensional distribution.} The limit law of the vector $\vec X(t)/\sqrt{c_2\log t}$ is determined by the limit laws of all its one-dimensional projections~\cite{Billingsley:1968}. Its characteristic function can be obtained directly from Eq.~\eref{result2}. Writing $\vec k=|\vec k|\,\hat{\vec k}$ with $\hat{\vec k}=\vec k/|\vec k|$, we have
\begin{equation}
\E\left[e^{i\vec k\cdot\vec X(t)/\sqrt{c_2\log t}}\right]=\E\left[e^{i|\vec k|\,Z_{\hat{\vec k}}(t)}\right],\qquad Z_{\vec e}(t)=\frac{\vec e\cdot\vec X(t)}{\sqrt{c_2\log t}},
\end{equation}
so the characteristic function of the vector at $\vec k$ is that of its projection onto $\hat{\vec k}$, evaluated at $|\vec k|$. By Eq.~\eref{result2}, every projection $Z_{\vec e}(t)$ converges in distribution to the Laplace law $M_0(z)=\frac12e^{-|z|}$. Because the potential is isotropic, $C_{\vec e}$ and hence the normalisation $\sqrt{c_2\log t}$ are the same for all directions $\vec e$. The Laplace law has characteristic function $\int\D z\,e^{iqz}\frac12e^{-|z|}=1/(1+q^2)$ for all real $q$, which is Eq.~\eref{charfun} with $\nu=0$. Setting $q=|\vec k|$ and $\vec e=\hat{\vec k}$ then gives, for every $\vec k\in\mathbb{R}^2$,
\begin{equation}
\E\left[e^{i\vec k\cdot\vec X(t)/\sqrt{c_2\log t}}\right]\to\frac{1}{1+|\vec k|^2} .
\end{equation}
Inverting the two-dimensional Fourier transform gives
\begin{equation}
\label{K0}
p(\vec x,t)\simeq\frac{1}{c_2\log t}\,\mathcal F_2\!\left(\frac{|\vec x|}{\sqrt{c_2\log t}}\right),\qquad \mathcal F_2(z)=\frac{1}{2\pi}K_0(z),
\end{equation}
which is exactly the scaling form found in~\cite{Basu:2024aa}, now with the explicit scale factor $c_2$ of~\eref{result2}. The two results are consistent. Integrating out one coordinate of $\frac{1}{2\pi}K_0$ gives
\begin{equation}
\int_{-\infty}^\infty\D\eta\,\frac{1}{2\pi}K_0\!\left(\sqrt{\xi^2+\eta^2}\right)=\frac12e^{-|\xi|} ,
\end{equation}
so the Laplace law~\eref{result2} is precisely the marginal of~\eref{K0}. In the language of~\eref{subordination}, $\vec X$ is asymptotically a two-dimensional isotropic Gaussian whose variance is exponentially distributed. This is the Kallianpur--Robbins law~\cite{Kallianpur:1953} for the occupation time of a planar Brownian motion. The mean-squared displacement follows from~\eref{variance},
\begin{equation}
\label{msd2}
\langle|\vec X(t)|^2\rangle\simeq 4c_2\log t=\frac{\log t}{2\pi D^2}\int\D^2x\,V^2 .
\end{equation}
In~\cite{Basu:2024aa} the prefactor of the logarithm was obtained within an approximation involving an ultraviolet cutoff. Equation~\eref{msd2} gives it exactly. For the Gaussian potential $V=V_0e^{-r^2/R^2}$ one has $c_2=V_0^2R^2/(16D^2)$.

\emph{Anisotropic potentials.} For a non-isotropic potential (still with $\int\D^2x\,\nabla V=0$, which holds for any decaying $V$), the same argument with~\eref{Cgeneral} gives $\E[e^{i\vec k\cdot\vec X(t)}]\to[1+h(1/t)\,\vec k^{\mathsf T}\mathsf C\,\vec k]^{-1}$. The limit law is an anisotropic bivariate Laplace distribution, $p(\vec x,t)\simeq(2\pi h\sqrt{\det\mathsf C})^{-1}K_0\big(\sqrt{\vec x^{\mathsf T}\mathsf C^{-1}\vec x/h}\big)$ with $h=h(1/t)$.

\emph{Higher dimensions.} For $d\ge3$ the resolvent is finite at $s=0$, i.e.\ $h(0)<\infty$, and Kasahara's theorem does not apply. In this transient case $\vec X(t)$ converges to a finite, non-universal random limit, consistent with~\cite{Basu:2024aa}.

\section{L\'evy-flight driver in one dimension}
\label{sec:levy}

Next we consider a driver that performs a symmetric L\'evy flight,
\begin{equation}
\E\big[e^{ikX(t)}\big]=e^{-tK|k|^\mu},\qquad 0<\mu\le2,
\end{equation}
with generalised diffusion constant $K$ (units of length$^\mu$/time). The case $\mu=2$, $K=D$ is Brownian motion. A one-dimensional L\'evy flight is recurrent for $\mu\ge1$ and transient for $\mu<1$. For $1<\mu<2$ we expand the resolvent
\begin{equation}
\hat G(x,s|y)=\frac1\pi\int_0^\infty\D k\,\frac{\cos k(x-y)}{s+Kk^\mu}
\end{equation}
for small $s$.

For $1<\mu<2$ we expand the resolvent
\begin{equation}
\hat G(x,s|y)=\int_{-\infty}^{\infty}\frac{\D k}{2\pi}\,\frac{e^{ik(x-y)}}{s+K|k|^\mu}=\frac1\pi\int_0^\infty\D k\,\frac{\cos k(x-y)}{s+Kk^\mu}
\end{equation}
for small $s$ by writing $\cos k(x-y)=1+[\cos k(x-y)-1]$. The first term is independent of $x$ and $y$ and diverges as $s\to0$. It defines
\begin{equation}
h(s)=\frac1\pi\int_0^\infty\frac{\D k}{s+Kk^\mu} .
\end{equation}
The substitution $k=(s/K)^{1/\mu}q$ gives $s+Kk^\mu=s(1+q^\mu)$ and $\D k=(s/K)^{1/\mu}\D q$, so that
\begin{equation}
h(s)=\frac{1}{\pi}\,\frac{s^{1/\mu-1}}{K^{1/\mu}}\int_0^\infty\frac{\D q}{1+q^\mu}.
\end{equation}
The remaining integral converges for $\mu>1$ and is evaluated by setting $w=q^\mu$:
\begin{equation}
\int_0^\infty\frac{\D q}{1+q^\mu}=\frac1\mu\int_0^\infty\D w\,\frac{w^{1/\mu-1}}{1+w}=\frac1\mu\,\Gamma\!\left(\frac1\mu\right)\Gamma\!\left(1-\frac1\mu\right)=\frac{\pi}{\mu\sin(\pi/\mu)} ,
\end{equation}
where we used the Beta-function integral $\int_0^\infty\D w\,w^{a-1}/(1+w)=\Gamma(a)\Gamma(1-a)$ for $0<a<1$. Hence
\begin{equation}
h(s)=\frac{s^{-(1-1/\mu)}}{\mu\,K^{1/\mu}\sin(\pi/\mu)} ,\qquad \alpha=1-\frac1\mu\in\left(0,\tfrac12\right).
\end{equation}
For $\mu=2$ and $K=D$ this reduces to the Brownian result $h(s)=1/(2\sqrt{Ds})$. For $\mu\to1^+$ the prefactor $1/\sin(\pi/\mu)$ diverges, signalling the crossover to the logarithmic behaviour of the Cauchy case (discussed below). For $0<\mu<1$, by contrast, the resolvent remains finite as $s\to0$,
\begin{equation}
\hat G(x,0|y)=\frac1\pi\int_0^\infty\D k\,\frac{\cos k(x-y)}{Kk^\mu}=\frac{\Gamma(1-\mu)\sin(\pi\mu/2)}{\pi K}\,|x-y|^{\mu-1},
\end{equation}
so there is no divergent part $h(s)$. The flight is transient and Kasahara's theorem does not apply.

The second term, with $\cos k(x-y)-1=O(k^2)$ at small $k$, has an integrand that behaves as $k^{2-\mu}$ near $k=0$. It therefore has a finite limit as $s\to0$, which defines $u(x,y)$, and the difference vanishes as a positive power of $s$, locally uniformly in $x,y$, as required for $\epsilon$. This gives
\begin{equation}
u(x,y)=\frac{1}{\pi K}\int_0^\infty\D k\,\frac{\cos k(x-y)-1}{k^\mu}=-\frac{|x-y|^{\mu-1}}{2K\,\Gamma(\mu)\,|\cos(\pi\mu/2)|} .
\end{equation}
The scale constant follows from~\eref{Cgeneral},
\begin{equation}
\label{Clevy}
C=\frac{1}{2\pi K}\int_{-\infty}^\infty\D k\,|k|^{2-\mu}\,|\hat V(k)|^2 ,
\end{equation}
which is finite for any potential with $\int|V|\D x<\infty$ and a sufficiently regular $\hat V$. For the Gaussian potential $V=V_0e^{-x^2/R^2}$,
\begin{equation}
\label{Clevygauss}
C=\frac{V_0^2R^{\mu-1}}{2K}\,2^{(3-\mu)/2}\,\Gamma\!\left(\frac{3-\mu}{2}\right).
\end{equation}

Kasahara's theorem now gives our main new result,
\begin{equation}
\label{resultlevy}
p(x,t)\simeq\frac{1}{c_\mu t^{\nu}}\,M_{\nu}\!\left(\frac{x}{c_\mu t^{\nu}}\right),\qquad \nu=\frac{\mu-1}{2\mu},\qquad c_\mu^2=\frac{C}{\mu K^{1/\mu}\sin(\pi/\mu)} ,
\end{equation}
with $M_\nu(z)=\frac12\MW_\nu(|z|)$. The mean-squared displacement is
\begin{equation}
\label{msdlevy}
\langle X^2(t)\rangle\simeq\frac{2c_\mu^2}{\Gamma(2-1/\mu)}\,t^{1-1/\mu} .
\end{equation}
Several features are worth noting:
\begin{itemize}
\item The typical displacement grows as $t^{(\mu-1)/(2\mu)}$, with an exponent that varies continuously between $1/4$ for $\mu=2$ and $0$ for $\mu\to1$. Since $Y(t)\sim t^{1/\mu}$, the condition $|X|\ll|Y|$ underlying~\eref{functional} holds.
\item The scaling function is universal within each class $\mu$. By~\eref{tails} its tails are stretched exponentials, $\ln p\sim-|z|^{2\mu/(\mu+1)}$, with exponent between $4/3$ ($\mu=2$) and $1$ ($\mu\to1$). In particular, although the driver has heavy power-law tails, the passive particle does not. Large jumps of the driver merely take it away from the interaction region and do not produce large displacements of $X$.

\item In the marginal case $\mu=1$ (Cauchy flight), $h(s)\simeq\log(1/s)/(\pi K)$ and $\alpha=0$. The displacement grows as $\sqrt{\log t}$ with a Laplace scaling function, with $C$ given by~\eref{Clevy} with $\mu=1$. The one-dimensional Cauchy driver is therefore in the same universality class as the projections of the two-dimensional Brownian case. For $0<\mu<1$ the flight is transient and $X(t)$ converges to a finite limit, as for Brownian motion with $d\ge3$.
\end{itemize}
Table~\ref{tab:classes} summarises the universality classes.

\begin{table*}[t]
\caption{Universality classes of the passive particle for short-range forces. In all recurrent cases $p(x,t)=\sigma_t^{-1}M_\nu(x/\sigma_t)$ with $\sigma_t^2=C\,h(1/t)$. Here $\MW_\nu$ is the M-Wright function and $K_0$ the modified Bessel function.}
\label{tab:classes}
\begin{ruledtabular}
\begin{tabular}{lccccc}
Driver & $\alpha$ & $h(1/t)$ & $\sigma_t$ & $\nu=\alpha/2$ & scaling function \\
\hline
BM, $d=1$ & $\frac12$ & $\frac{\sqrt t}{2\sqrt D}$ & $t^{1/4}$ & $\frac14$ & $\frac12\MW_{1/4}(|z|)$\\[1ex]
L\'evy, $d=1$, $1<\mu<2$ & $1-\frac1\mu$ & $\frac{t^{1-1/\mu}}{\mu K^{1/\mu}\sin(\pi/\mu)}$ & $t^{\frac{\mu-1}{2\mu}}$ & $\frac{\mu-1}{2\mu}$ & $\frac12\MW_{\nu}(|z|)$\\[1ex]
Cauchy, $d=1$ ($\mu=1$) & $0$ & $\frac{\log t}{\pi K}$ & $\sqrt{\log t}$ & $0$ & $\frac12e^{-|z|}$\\[1ex]
BM, $d=2$ & $0$ & $\frac{\log t}{4\pi D}$ & $\sqrt{\log t}$ & $0$ & $\frac12e^{-|z|}$ (proj.), $\frac{1}{2\pi}K_0(|\vec z|)$\\[1ex]
BM $d\ge3$; L\'evy $\mu<1$ & -- & finite & $O(1)$ & -- & non-universal
\end{tabular}
\end{ruledtabular}
\end{table*}

\section{Numerical verification}
\label{sec:numerics}

We simulated the functional~\eref{functional} directly, with units $V_0=R=D=K=1$. We used the Gaussian potential $V=e^{-|\vec x|^2}$ in $d=1,2$ and, to test the role of symmetry, the asymmetric potential $V=(1+2x)e^{-x^2}$ in $d=1$, for which $\int V^2\D x=\sqrt{2\pi}$. The driver was advanced with time step $\Delta t=0.01$ (Brownian motion) or $\Delta t=0.02$ (L\'evy flights), and $X$ was accumulated as $\sum f(Y)\Delta t$. Increments of the L\'evy flight were generated with the Chambers--Mallows--Stuck algorithm~\cite{Chambers:1976}. For Brownian drivers we used the fact that the force is negligible ($<10^{-6}$) for $|\vec Y|>4$. Whenever $|\vec Y|>6$, an exact Gaussian step of standard deviation $(|\vec Y|-4)/4$ per coordinate was taken, with no contribution to $X$. This allows times up to $t=10^5$ ($d=1$) and $t=10^8$ ($d=2$) to be reached with $4\times10^4$ and $10^5$ independent trajectories, respectively. For L\'evy flights, which can jump into the interaction region from arbitrarily far away, no such acceleration was used, and we simulated $10^4$ trajectories up to $t=10^4$ for $\mu=1.5$ and $\mu=1.25$.

\begin{figure}[t]
\centering
\includegraphics[width=\textwidth]{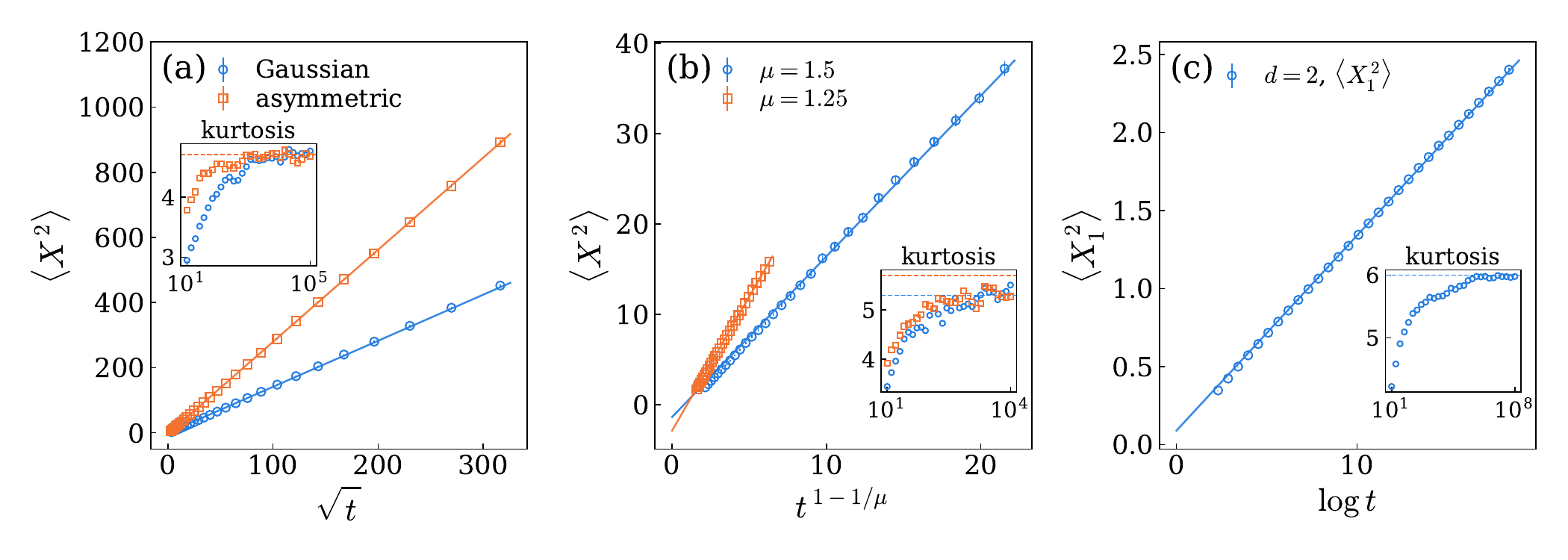}
\caption{Mean-squared displacement of the passive particle. (a) Brownian driver in $d=1$, Gaussian (circles) and asymmetric (squares) potentials, versus $\sqrt t$. (b) L\'evy-flight drivers with $\mu=1.5$ and $\mu=1.25$, versus $t^{1-1/\mu}$. (c) Brownian driver in $d=2$, single component $\langle X_1^2\rangle$, versus $\log t$. Lines have the exact slopes~\eref{msd1}, \eref{msdlevy} and~\eref{msd2}, with the intercept fitted to account for subleading corrections. Insets: kurtosis $\langle X^4\rangle/\langle X^2\rangle^2$ (symbols) and its universal limit (dashed).}
\label{fig:msd}
\end{figure}

Figure~\ref{fig:msd} shows the mean-squared displacement. In each case $\langle X^2\rangle$ is plotted against the predicted growth law ($t^{1/2}$, $t^{1-1/\mu}$ or $\log t$) and compared with the exact asymptotic slopes~\eref{msd1}, \eref{msdlevy} and~\eref{msd2}. These slopes contain no adjustable parameters. Subleading corrections to~\eref{variance} are of relative order $1/h(1/t)$ and appear as constant offsets in these plots. The measured slopes agree with the predictions, including the factor $2$ between the asymmetric and the symmetric potential in $d=1$, which arises solely from the ratio of the values of $\int V^2$.

\begin{figure}[t]
\centering
\includegraphics[width=\textwidth]{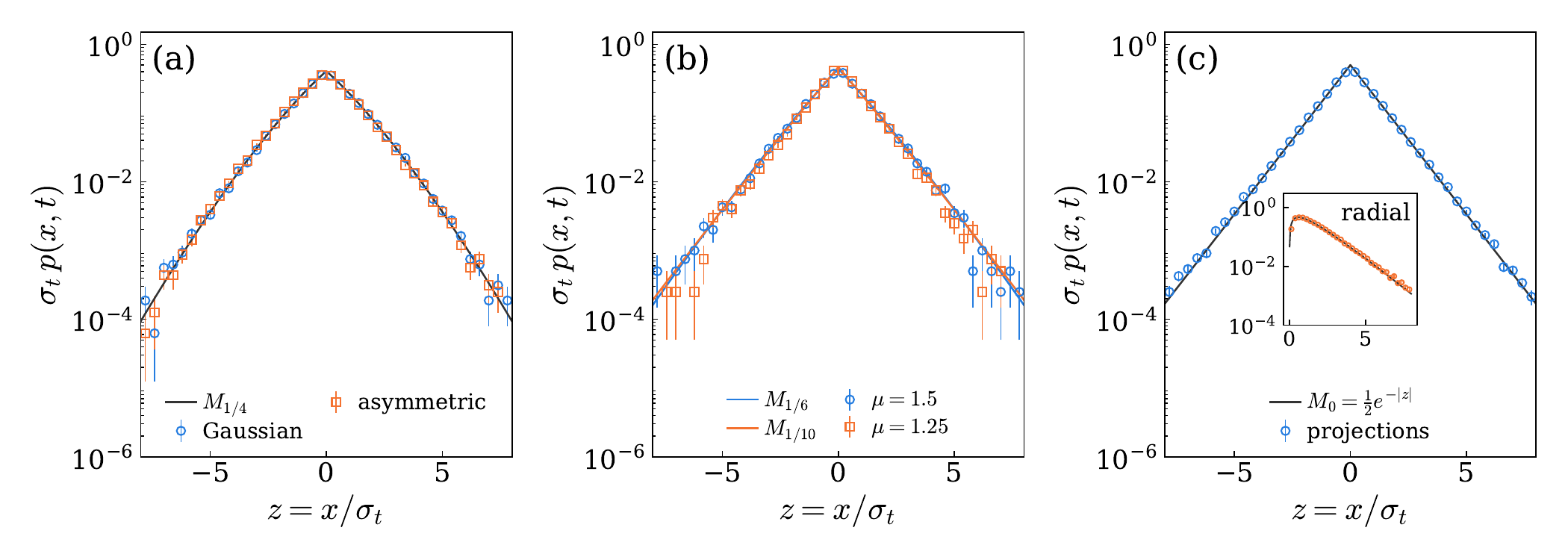}
\caption{Rescaled displacement distributions at the largest simulated times, $\sigma_tp(x,t)$ versus $z=x/\sigma_t$ with $\sigma_t=\sqrt{C h(1/t)}$ computed from the theory without fitting parameters. (a) Brownian driver in $d=1$ at $t=10^5$: Gaussian and asymmetric potentials, with $M_{1/4}$ (line). (b) L\'evy-flight drivers at $t=10^4$: $\mu=1.5$ with $M_{1/6}$ and $\mu=1.25$ with $M_{1/10}$. (c) Brownian driver in $d=2$ at $t=10^8$: projections with the Laplace distribution $M_0$. Inset: radial distribution $p(|\vec z|)$ with $|\vec z|K_0(|\vec z|)$.}
\label{fig:pdf}
\end{figure}

Figure~\ref{fig:pdf} shows the distributions of $X(t)$ at the largest simulated times, rescaled by the predicted $\sigma_t=\sqrt{C\,h(1/t)}$, again without any fitting. They collapse onto the predicted scaling functions $M_{1/4}$ (Brownian, $d=1$, for both the symmetric and the asymmetric potential), $M_{1/6}$ ($\mu=1.5$) and $M_{1/10}$ ($\mu=1.25$), and $M_0$ (projections in $d=2$), and the radial distribution in $d=2$ agrees with~\eref{K0}. The kurtosis of $X$ is also a universal number, $\langle X^4\rangle/\langle X^2\rangle^2\to6\Gamma(1+\alpha)^2/\Gamma(1+2\alpha)$, equal to $3\pi/2\approx4.71$, $5.30$, $5.70$ and $6$ for $\alpha=\frac12,\frac13,\frac15,0$. It is compared with the simulations in the insets of figure~\ref{fig:msd}. The kurtosis approaches its limit slowly, with corrections of relative order $1/h(1/t)$. This is most visible for $\mu=1.25$, where $h(1/t)\propto t^{0.2}$ and the kurtosis at $t=10^4$ ($\approx5.3$) is still below its limit.

\section{Conclusion}
\label{sec:conclusion}

Kasahara's occupation-time limit theorem gives a compact and exact description of the universal long-time dynamics of a passive particle driven through a short-range interaction by a recurrent random driver. The universality class is set by a single exponent $\alpha$, the index of regular variation of the driver's resolvent, and the scaling function is always the bilateral M-Wright distribution of order $\alpha/2$. Physically, this is a Gaussian whose variance is the Mittag-Leffler distributed time that the driver spends near the passive particle. All the details of the potential and the driver's short-time motion enter through the single constant~\eref{Cgeneral}, which we obtained in closed form. For Brownian drivers this confirms and completes the results of~\cite{Basu:2024aa}: it gives the scale factors explicitly, shows that the one-dimensional result does not require a symmetric potential, and derives the two-dimensional $K_0$ law from its one-dimensional projections. For L\'evy-flight drivers it yields a continuous family of new universality classes that interpolates between the one-dimensional Brownian and the marginal logarithmic case.

Because the theorem only requires the resolvent structure~\eref{propagator}, the results extend directly to other recurrent Markov drivers, for example drivers in confining or logarithmic potentials, Bessel processes, or run-and-tumble motion, whose long-time resolvent has the Brownian form. Functionals of the type~\eref{functional} also appear in the problem of a passive tracer in dilute active suspensions~\cite{Baule:2023aa}, where the characteristic function of displacements must be determined conditionally on the starting point of the underlying process. Extending the moment method of section~\ref{sec:theorem} to this setting should allow its long-time asymptotics to be treated in the same way.

\end{document}